\documentclass[11pt,letterpaper]{article}
\usepackage[margin=1in]{geometry}
\usepackage{amsmath,amssymb,amsthm,booktabs,microtype,needspace}
\usepackage{graphicx,flafter}
\usepackage{placeins}
\usepackage[authoryear,round]{natbib}
\usepackage[colorlinks=true,citecolor=black,urlcolor=blue,linkcolor=black]{hyperref}
\newtheorem{proposition}{Proposition}
\title{Designing Information and Downstream Allocation: \\The Case of Amazon’s Buy Box}
\author{Luhua Yang \and Thibaut Horel \and Munther A. Dahleh}
\date{November 30, 2026}
\begin{document}
\maketitle
\begin{abstract}
Motivated by Amazon's Buy Box, we ask whether a platform can get sellers to follow a price recommendation when they remain free to set their own prices. The platform earns a commission on sales revenue and chooses how much extra exposure a seller gets by undercutting its rival. When both sellers have the same known cost and the platform reveals demand, we derive the exposure elasticity needed at a tie to support the commission-maximizing price. For softmax and other rules that satisfy our curvature condition, both sellers then charge that price in the unique pure Nash equilibrium. In six months of reconstructed Amazon offer histories, sellers charging more than their rivals are less likely to be featured. In 42\% of matched product half-hours, the featured seller charged more than the cheapest observed offer.


\end{abstract}

\section{Introduction}
When several sellers offer the same product on Amazon, Amazon groups their offers on one product page for customers. A buyer can purchase a featured offer using the Add to Cart or Buy Now button in the Buy Box, and it takes another step to see the other offers \citep{amazon}. Using Amazon sales and placement data, \citet[p.~2081]{leemusolff} estimate that ``95\% of consumers consider only the Buybox offer.'' A seller that raises its price therefore faces two potential losses: fewer buyers may purchase at the higher price, and Amazon may feature a rival's offer instead.

The seller featured on one buyer's visit need not be featured on the next. As an Amazon representative explains, ``When no single offer is clearly more attractive, the Featured Offer may rotate among the best offers.''\footnote{Ana\_Amazon, \href{https://sellercentral-europe.amazon.com/seller-forums/discussions/t/5f2710cc-54f0-42ab-9414-022c4ccc6673?postId=eb654aac-4059-4a54-ae43-39fe1611140d}{reply on Amazon Seller Forums about Featured Offer selection}.} Amazon reports a seller's Featured Offer percentage as the share of product page views on which its offer was featured \citep{rotation}. Rotation changes the reward for undercutting: a seller that charges a cent less than its rival can gain a slightly larger share of views without winning them all.

Amazon also gives sellers a Featured Offer Expected Price (FOEP): the listing price at or below which a particular offer can expect to be featured. Competing offers can change, so meeting that price does not guarantee placement \citep{foepapi}. Besides that, there is a natural preference of different prices: the platform earns a commission on sales revenue, but the seller has to cover the cost of each unit it sells. This raises our question: can the platform attribute exposure so that sellers themselves want to charge the price that maximizes platform commission?

In our model, the platform recommends one price to both sellers rather than a separate price for each offer. The sellers then choose their prices simultaneously. A featured seller charging $p$ faces demand $w-bp$, with demand intercept $w$ and slope $-b<0$. For a numerical exmaple, take $w=18$, $b=1$, and a common break-even cost of \$6. The platform wants the price to be \$9 because that is where sales revenue, $p(18-p)$, is maximized. The seller, however, has to cover its cost on each unit it sells, so if its chance of being featured stayed the same then it would rather charge \$12, the price that maximizes $(p-6)(18-p)$. Now fix the rival at \$9. To keep the seller there too, the platform has to make a price increase costly with lost exposure, and same for price cut. With known costs and disclosed demand, we characterize the exposure elasticity that balances these incentives at the recommended price and give a curvature condition under which both sellers following it is the unique pure Nash equilibrium.

To see how featured placement varies with price, we use six months of reconstructed Amazon offer histories and compare the recorded winners within products. In the pooled fit, a 1\% increase in one seller's price, holding rival prices fixed, is associated with about 6\% lower odds of being featured relative to any given rival. The association is steeper in markets where Amazon Retail has a recorded offer, and it also varies by product category: the estimated response to price is much weaker in electronics than for home products.\footnote{In the all-seller fit the price sensitivities are $1.96$ for electronics (77 products; 95\% interval $[-0.54,4.46]$) and $7.55$ for home products (109 products; $[5.33,9.78]$). Section~\ref{sec:evidence} reports all five product groups.} One hypothesis is that electronics sellers have better outside options: if they can reach the same buyers through Best Buy for example. Amazon may have more reason to keep them from leaving and may put less weight on price when awarding the Buy Box. It is worth noting that our estimates describe how price and placement move together, we are not claiming an identification of Amazon's allocation rule.

\paragraph{Related literature.}
Among papers on platform design, \citet{johnson} study how steering changes competition among sellers using pricing algorithms. \citet{gur} also let promotion depend on price, but ask what a seller learns about the value of being featured from the sales it makes. Closest in their use of featured placement, \citet[Theorems 3--5]{friedler} characterize the prices that prominence can sustain in a sequential-search model. We ask what shape of a smooth allocation rule is enough to support the platform's commission-maximizing price.

The distinction from information design concerns what the platform commits to. In \citet*{bdh}, players report private information, receive a recommendation and then choose an action. The designer takes the downstream game as given and can charge for recommendations. In our known-cost benchmark, sellers report nothing and pay no transfer for the recommendation. Demand is fully revealed, but the platform also chooses the downstream game: its allocation rule determines how much exposure a seller loses when it raises its price.

\paragraph{Outline.}
Section~\ref{sec:model} sets out the game, its timing and the sellers' incentive constraints. Section~\ref{sec:general-allocation} studies price obedience when costs are known, and Section~\ref{sec:evidence} uses the offer histories to examine how featured placement varies with price.

\section{The game, timing and implementation problem}\label{sec:model}
\subsection{The downstream pricing game}
Two third-party sellers offer the same product, and the platform does not compete here. Seller $i$ has a physical unit cost $k_i$ and pays a fixed commission $\tau\in(0,1)$ on sales revenue, so its break-even cost is $c_i=k_i/(1-\tau)$. The demand conditional on being featured is $D(p_i,w)=w-bp_i$, where $w$ is the demand state and $b>0$ is fixed and commonly known. Linear demand lets us compare the price the platform wants with the price the seller would choose on its own, and we restrict prices to those with nonnegative demand.

Let $P_i(w,\mathbf p)$ denote seller $i$'s probability of being featured in state $w$, given posted prices $\mathbf p=(p_1,p_2)$.
At every price profile the platform features exactly one seller, so $P_i\ge0$ and $P_1+P_2=1$. We assume that only the featured offer makes sales, which abstracts from purchases through other offers. Seller profit and platform commission are then
\begin{align}
\pi_i(\mathbf p;w,c_i)&=(1-\tau)(p_i-c_i)(w-bp_i)P_i,\\
\rho(\mathbf p;w)&=\tau\sum_{i=1}^2P_i p_i(w-bp_i).
\end{align}
The allocation rule may depend on demand, and sellers know the rule but remain free to choose their prices. We model the decisions of their pricing algorithms as profit-maximizing choices in a static game and leave learning dynamics aside. We have attempted some researches on dynamic games, and we remain interested in characterizing the dynamic information game in future work.

\subsection{Commitment and the information timeline}
The demand prior distribution, $b$, $c$, and $\tau$ are common knowledge among platform and sellers. We assume that the platform observes the demand state $w$ before the sellers do and that it maximizes one period's commission.\footnote{The informational assumption was motivated by a conversation with an Amazon pricing scientist, who described to the first author how competitor prices and seasonal patterns enter the demand forecast for an individual product (personal communication, 2026).}

The platform announces its recommendation rule and its allocation rule before it learns demand. Sellers thus know how their prices will be used, although they do not yet know which demand state they will face. As Table~\ref{tab:timeline} shows, they choose their prices after the public recommendation, which is common to both sellers and reveals demand, whereas Amazon's FOEP is specific to each offer. Once sellers know the rule $\lambda^*(w)$ in Table~\ref{tab:timeline}, the recommendation tells them which sensitivity applies; announcing the number separately would tell them nothing new. This differs from choosing $\lambda$ at the same time as sellers set prices, as we show in Section~\ref{sec:rotation}.

\begin{table}[!ht]
\centering\small
\caption{Information available to the participants at the different stages of the game.}
\label{tab:timeline}
\begin{tabular}{@{}p{.22\textwidth}p{.71\textwidth}@{}}
\toprule
Stage & Information and choice\\
\midrule
Rule design & Before observing $w$, the platform publicly commits to $f(w)$ and, under softmax, to the price sensitivity $\lambda^*(w)=2c/(f(w)-c)$ that makes $f(w)$ a best reply to itself.\\
Demand and disclosure & The platform observes $w$ and announces $f(w)=w/(2b)$. Sellers infer both $w$ and the applicable $\lambda^*(w)$.\\
Pricing and allocation & Sellers post prices simultaneously. The platform applies the committed sensitivity to those prices, features one offer and earns commission on sales.\\
\bottomrule
\end{tabular}
\end{table}
\FloatBarrier

\subsection{Known costs and feasible prices}
For the known-cost benchmark, $c_1=c_2=c>0$ is common knowledge, and the common demand prior is supported on $[\underline w,\overline w]$ with
\begin{equation}\label{assumption}
\underline w>2bc.
\end{equation}
Once demand is revealed, each seller may choose any price in $(c,w/b]$. A price below cost loses money if the seller makes a sale; a price at cost or at the choke price $w/b$ earns zero. Under the positive allocation rules we study, any price strictly between those endpoints earns positive profit.

Known cost is a benchmark, not a claim that Amazon observes production costs. In a study of 1,641 best-selling products, \citet*[pp.~1339--1340]{chenmw} identified 543 sellers likely to use pricing algorithms. Amazon's own Automate Pricing tool asks sellers to set a minimum price \citep{automate}. Such a floor could give the platform information about costs without revealing them exactly.\footnote{A representative of a seller-software provider described a similar design to the first author (personal communication, 2026). The tool used a competitive reference price as a ceiling, and the seller could price below it.}

\subsection{The target and the incentive constraints}
In state $w$, the platform earns $\rho(\mathbf p;w)=\tau\sum_{i=1}^2 P_i(w,\mathbf p)\,p_i(w-bp_i)$. Each featured seller's sales revenue satisfies $p_i(w-bp_i)=w^2/(4b)-b(p_i-w/(2b))^2$. Since the exposure shares sum to one, commission is bounded by
\begin{equation}\label{revenue-bound}
\rho(\mathbf p;w)\le\frac{\tau w^2}{4b}.
\end{equation}
Both sellers charging $f(w)=w/(2b)$ attain this bound regardless of how exposure is divided. The platform therefore recommends $f(w)$. Since $b$ is known, the recommendation reveals $w$.\footnote{If $b$ were random, the recommendation would reveal only the ratio $w/b$, and two markets with the same recommended price could have different sales volumes.}

We ask whether $(f(w),f(w))$ is a Nash equilibrium of the resulting complete-information pricing game. For seller 1 this requires
\begin{equation}
\pi_1(f(w),f(w);w,c)\ge\pi_1(p_1,f(w);w,c)
\quad\text{for every feasible }p_1,
\end{equation}
and likewise for seller 2. We call this condition \emph{price obedience}. With a partially informative recommendation, sellers would compare expected payoffs given what they learned. Here the recommendation leaves no uncertainty about demand, so obedience is exactly the ordinary best-response condition above.

\section{Known costs: making the target obedient}\label{sec:general-allocation}
\subsection{The local incentive gap}
Fix a demand state $w$ and retain linear demand. For this section we write $p=p_i$ for the price of the seller considering a deviation and $q=p_j$ for its rival's price. Write $P(p,q)$ for the corresponding allocation probability, suppressing the known state. For any differentiable, positive anonymous rule, $P(p,q)+P(q,p)=1$. At a common interior price $p$, define the exposure elasticity by
\[ 
e(p)=-\left.\frac{\partial\log P(p,q)}{\partial\log p}\right|_{q=p},
\]
where the rival's price is held fixed in the derivative. Differentiating the seller's log profit gives the necessary condition for a symmetric interior Nash equilibrium:
\begin{equation}\label{general-foc}
\underbrace{\frac{p}{p-c}}_{\text{margin gain}}
-\underbrace{\frac{bp}{w-bp}}_{\text{conversion loss}}
=\underbrace{e(p)}_{\text{allocation loss}}.
\end{equation}
At the platform's preferred price $f=w/(2b)$, the conversion loss is one. With exposure held fixed, the seller still gains from raising its price because it saves the cost of producing the units it no longer sells. To offset that gain, the rule must have $e(f)=f/(f-c)-1=c/(f-c)$. This pins down the slope at a tie. It does not tell us whether a seller could profit from a larger deviation, and we will then show a curvature condition later to ensure it is globally maximal.

\subsection{Global implementation}
Suppose the platform can choose among rules that allocate exposure according to the ratio of the two prices. We index each rule by the exposure elasticity it delivers at a tie:
\begin{equation}\label{general-score-link}
P_\theta(p,q)=G_\theta(p/q),\qquad
-\frac{G_\theta'(1)}{G_\theta(1)}=\theta,\qquad \theta\ge0.
\end{equation}
Here $G_\theta:(0,\infty)\to(0,1)$ is twice continuously differentiable and nonincreasing, with $G_\theta(r)+G_\theta(1/r)=1$. At equal prices each seller gets half the views, whatever $\theta$ is. What the platform chooses is how quickly a seller loses views when it raises its price above its rival's. Two rules can agree on that slope and still treat a larger price increase differently. We assume that $h_\theta(z)=\log G_\theta(\exp z)$ is concave in the log price ratio $z$: as a seller becomes more expensive relative to its rival, the elasticity of exposure loss does not fall.

\begin{proposition}[Implementation by a relative-price rule]\label{general-result}
Let both sellers have known cost $c>0$, let $w>2bc$ be publicly revealed, and let prices lie in $(c,w/b]$. Under \eqref{general-score-link} and the curvature condition above, the pricing game has a unique pure Nash equilibrium. Both sellers charge the unique price $p$ satisfying \eqref{general-foc} with $e(p)=\theta$. This price falls strictly as $\theta$ increases. In particular, the platform implements its commission-maximizing price $f=w/(2b)$ by choosing
\begin{equation}\label{general-static-design}
\theta^*=e^*=\frac{c}{f-c}=\frac{2bc}{w-2bc}.
\end{equation}
\end{proposition}

If the platform's choice of rules is restricted, it can implement $f$ within this family only if one of the available rules has tie elasticity $\theta^*$. Under the stated curvature condition, finding such a rule is also sufficient.

\begin{proof}
Write $M(p)=p/(p-c)-bp/(w-bp)$ for the seller's marginal gain in \eqref{general-foc} before accounting for exposure. It decreases strictly from $+\infty$ to $-\infty$ as $p$ rises from $c$ to $w/b$. Against a rival charging $q$, the derivative of log profit with respect to log price is
\[
M(p)+h_\theta'(\log(p/q)).
\]
The first term is strictly decreasing in $p$ and the second is nonincreasing, so any interior zero is the unique best response. The choke price earns zero while any interior price earns positive profit. At a tie $h_\theta'(0)=-\theta$, so the unique solution of $M(p)=\theta$ is a best response to itself.

To rule out an asymmetric equilibrium, suppose one seller charges $p>q$. Then $M(p)<M(q)$ and, by concavity, $h_\theta'(\log(p/q))\le h_\theta'(\log(q/p))$. The higher-priced seller's log-profit derivative is therefore strictly smaller than the lower-priced seller's. They cannot both be zero, as an interior equilibrium would require. Finally, since $M$ is strictly decreasing, its solution falls with $\theta$. Evaluating $M$ at $f$ gives \eqref{general-static-design}, and both sellers charging $f$ attain the commission bound \eqref{revenue-bound}.
\end{proof}

The positive-cost assumption matters on this price interval. At $c=0$, uniform exposure already implements $f$. On $(0,w/b]$, the same calculation gives $M(p)=1-bp/(w-bp)<1$: for $0<\theta<1$ the equilibrium price is below $f$, while for $\theta\ge1$ there is no positive pure equilibrium.

\paragraph{Checking curvature for logit and probit.}
For a symmetric logistic or standard normal CDF $H$ with $H'(0)>0$, set $G_\theta(r)=H(-a\log r)$ with $a=\theta/[2H'(0)]$. Then $G_\theta(1)=1/2$, its exposure elasticity at a tie is exactly $\theta$, and $h_\theta(z)=\log H(-az)$ is concave if $\log H$ is concave. For the logistic CDF, $(\log H)''=-H(1-H)<0$. For the standard normal CDF $\Phi$ with density $\phi$,
\[
(\log\Phi)''(z)=-\frac{\phi(z)}{\Phi(z)}\left[z+\frac{\phi(z)}{\Phi(z)}\right]<0.
\]
The bracket is positive for $z\ge0$, and for $z<0$ as well because $\phi(z)=\int_{-\infty}^z(-t)\phi(t)\,dt>-z\Phi(z)$. Both rules therefore satisfy the curvature condition.

\subsection{Softmax as an implementation}\label{sec:rotation}
We can model rotation by giving the two offers weights $p^{-\lambda}$ and $q^{-\lambda}$ and dividing exposure in proportion to those weights. This results in the softmax rule, the logistic case of \eqref{general-score-link} with $\theta=\lambda/2$:
\begin{equation}\label{primitive}
P(p,q)=\frac{1}{1+(p/q)^\lambda},\qquad e=\lambda/2.
\end{equation}
Here $\lambda$ measures the sensitivity of the exposure \emph{odds} to relative price; the elasticity of the exposure \emph{probability} at a tie is $\lambda/2$. At a tie each seller gets half the views whatever $\lambda$ is, so pricing incentives come from what happens when one seller breaks the tie. Softmax assumes that the exposure odds, $P(p,q)/(1-P(p,q))=(q/p)^\lambda$, depend on the percentage undercut rather than the dollar amount. In the \$9 example with $\lambda=4$, for instance, cutting to \$8.99 while the rival stays at \$9 raises the seller's share from $50\%$ to about $50.11\%$. So $\lambda$ tells us how strongly the rotation favors the cheaper offer, not how often the Buy Box changes hands over time.

Just to give some micro-foundation of this implementation, the same formula arises if each offer receives a score equal to $-\lambda\log p$ plus an independent standard Gumbel shock and the higher score wins \citep[Section 3.1]{train}, which is a convenient way to think about the shares that rotation produces.

What price will the sellers charge once the platform chooses $\lambda$? With two offers, the softmax share in \eqref{primitive} is the logistic CDF evaluated at $\lambda\log(q/p)$. Proposition~\ref{general-result} therefore applies: under \eqref{assumption}, every finite $\lambda\geq 0$ gives a unique pure Nash equilibrium in which both sellers charge the same price.

To find that price, consider a seller that raises its price while its rival holds still. The left side of \eqref{general-foc} measures what the seller gains from a higher margin after accounting for lost sales but before accounting for lost exposure. This net gain falls strictly from $+\infty$ to $-\infty$ as $p$ rises from $c$ to $w/b$, and it is zero at the seller's monopoly price $p_S=(w+bc)/(2b)$. Under softmax, the exposure loss at a tie is $\lambda/2$. The two effects therefore balance at exactly one price in $(c,p_S]$. Substituting $e=\lambda/2$ into \eqref{general-foc} and clearing denominators gives the quadratic
\[
b(4-\lambda)p^2+(\lambda-2)(w+bc)p-\lambda cw=0,
\]
and for $\lambda>0$ its root in $(c,w/b)$ is
\begin{equation}
p^*(w,\lambda)=\frac{2\lambda cw}{(\lambda-2)(w+bc)+\sqrt{(\lambda-2)^2(w-bc)^2+16bcw}},
\end{equation}
which remains well defined at $\lambda=4$. At $\lambda=0$ exposure does not respond to price and both sellers charge $p_S$, and as $\lambda$ increases their equilibrium price falls strictly toward $c$, so that for fixed $w$ intensities in $[0,\infty)$ and prices in $(c,p_S]$ are in one-to-one correspondence. In the limit $\lambda\to\infty$, the lower of two distinct prices wins placement with probability approaching one.

Reading the first-order condition in reverse, the platform can implement any target $f\in(c,p_S]$ by setting
\begin{equation}
\lambda(f;w)=2\left[\frac{f}{f-c}-\frac{bf}{w-bf}\right].
\end{equation}
For the commission-maximizing target $f=w/(2b)$, this is
\begin{equation}
\lambda^*(w)=\frac{4bc}{w-2bc}=\frac{2c}{f(w)-c}.
\end{equation}

\begin{figure}[!ht]
\centering
\includegraphics[width=\textwidth]{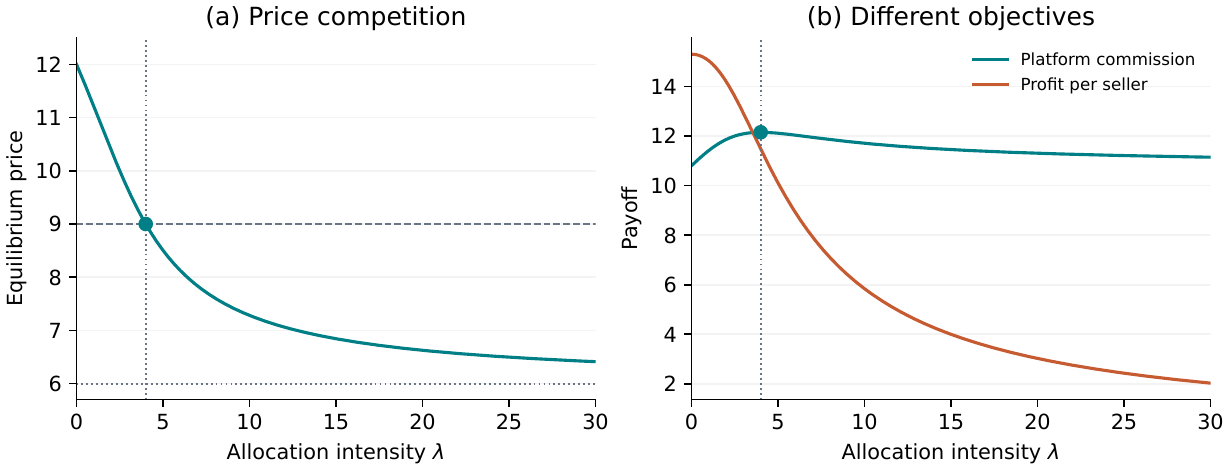}
\caption{Allocation sensitivity links monopoly pricing to competitive pricing. Parameters are $w=18$, $c=6$, $b=1$ and $\tau=.15$. Uniform allocation supports the seller monopoly price $12$; intensity $\lambda=4$ implements the platform target $9$. The dots mark the target and the commission maximum, respectively. Further increasing sensitivity lowers both the equilibrium price and commission.}
\label{fig:static-design}
\end{figure}

\paragraph{Commission along the equilibrium branch.}
At intensity $\lambda^*(w)$, $f$ is the unique pure equilibrium price by Proposition~\ref{general-result} and the best price for the platform by \eqref{revenue-bound}. Along the equilibrium price curve, the derivative of commission is $\tau(w-2bp^*)\,\partial p^*/\partial\lambda$, so increasing sensitivity raises commission up to $\lambda^*(w)$ and lowers it thereafter. As Figure~\ref{fig:static-design} shows, stronger price competition keeps pushing the equilibrium price down after it has passed the platform's preferred price.

\paragraph{Economic interpretation.}
When exposure is independent of price, the sellers charge what a merged seller would charge, because each maximizes its half of the same profit function. Neither has to threaten to punish the other for undercutting, as it might in a repeated game, so this price is a benchmark and not evidence of collusion. The equilibrium branch connects three benchmarks:
\begin{center}\small
\begin{tabular}{lll}
\toprule
Allocation & Common equilibrium price & Incentive\\
\midrule
Uniform: $\lambda=0$ & $(w+bc)/(2b)=f+c/2$ & Seller monopoly pricing\\
Designed: $\lambda=\lambda^*(w)$ & $f=w/(2b)$ & Platform revenue target\\
Limit: $\lambda\to\infty$ & $c$ & Bertrand competition toward cost\\
\bottomrule
\end{tabular}
\end{center}
At the seller monopoly price, the margin gain from a price increase just offsets the loss in conversion. For $\lambda>0$, raising price also costs the seller exposure, and a seller facing a rival at the monopoly price would rather undercut. The platform changes that unilateral incentive without changing the sellers' preference over the prices they would charge together.

What if the platform did not move first? Hold demand and cost publicly known, and let the platform choose $\lambda$ at no cost simultaneously with the two sellers' prices. At any common price $p$, commission is $\tau p(w-bp)$ whatever $\lambda$ is: reallocating a sale between two equally priced offers changes nothing. For each finite $\lambda$, both sellers are best responding at $p^*(w,\lambda)$, and the platform cannot gain by changing $\lambda$ alone. Every such triple is therefore a Nash equilibrium of the simultaneous game. The target $f$ remains possible without commitment, but so does the seller monopoly price, and it is choosing the rule first that selects between them.

Return to the example with $w=18$, $c=6$ and $b=1$. With $\tau=.15$, setting intensity to $4$ implements a price of $9$, at which the platform earns $12.15$ and each seller earns $11.475$. Both sellers would earn more ($15.30$ each) if they both charged $12$, but the platform's commission would fall to $10.80$. Below the target intensity, cutting the price raises sales revenue because the additional sales more than offset the lower price, and beyond the target the same trade goes the other way.

The required intensity falls with demand and rises with cost:
\[
\frac{\partial\lambda^*}{\partial w}
=-\frac{4bc}{(w-2bc)^2}<0,\qquad
\frac{\partial\lambda^*}{\partial c}
=\frac{4bw}{(w-2bc)^2}>0.
\]
With higher demand, the platform target lies farther above cost, so a proportional price increase adds less to the seller's margin and less allocation sensitivity is needed, whereas a higher seller cost widens the incentive gap and requires more. As $w$ falls toward $2bc$, the target approaches cost and the required intensity grows without bound, which is why \eqref{assumption} requires $\underline w>2bc$.

\FloatBarrier
\subsection{An example where local sensitivity is not enough}
The required elasticity is measured at just one price, yet Proposition~\ref{general-result} imposes a condition on the whole allocation rule. To see why, consider two rules that agree at the target in both first and second derivatives. A small deviation is unprofitable under either rule, but a seller can gain from a larger deviation under one of them.

Let $c=.2$, $D(p)=1-p$, and $f=.5$ on $(.2,1]$. For $0<a\le1/2$, define
\[
P_a(p,q)=\frac12-a\tanh\left(\frac{2}{3a}(p-q)\right).
\]
These rules depend on the price difference rather than the log-price ratio, so Proposition~\ref{general-result} does not cover them and we check them directly. Each rule is smooth, anonymous and strictly decreasing in own price. At $p=q=f$, it has $P_a=1/2$, $P_{a,p}=-2/3$ and zero second allocation derivatives. Thus $e(f)=-2fP_{a,p}(f,f)=2/3$ for every $a$, and a seller that follows earns $.075$. For $g_a(p)=(p-c)(1-p)P_a(p,f)$, direct differentiation shows that $g_a'(f)=0$ and $g_a''(f)=-19/15<0$.

At $a=.5$, allocation is logistic in the price difference, and both $\log[(p-c)(1-p)]$ and $\log P_a(p,f)$ are concave in $p$, the first strictly so, which makes the stationary target the global best response. At $a=.01$, by contrast, a seller that deviates to $.6$ keeps an allocation strictly above $.49$, hence a profit strictly above $.16\times.49=.0784>.075$, and the target fails global obedience despite identical diagonal allocation derivatives and a strict local maximum.

The two rules agree about what happens when the seller moves its price a little, but they disagree about how much of the Buy Box the seller keeps after a larger increase, and under the second rule it keeps enough to make the increase pay. Log concavity is one way to make the local calculation sufficient, and there may be others.

\FloatBarrier

\section{Empirical implications and preliminary evidence}\label{sec:evidence}
In the model, a seller that raises its price while its rivals hold theirs fixed loses exposure, and it also sells less if it keeps the Buy Box. Our offer histories record sellers' prices and which seller held the Buy Box, so we can study the first relationship by comparing relative prices with recorded winners. The known-cost model also predicts that, holding cost and the demand slope fixed, the platform makes exposure less sensitive to price when demand is high. Testing that prediction would require a measure of demand independent of the posted prices, a point we return to in Section~\ref{sec:histories-limits}.

\subsection{Reconstructing the competing offers}
We reconstruct offers at half-hour intervals from May 6--November 5, 2026, using Keepa histories for a convenience sample of 1024 products, of which 1022 cover at least part of the window. For each half-hour we use only the offer and Buy Box information recorded by then, taking the latest available entry \citep{keepa}, and if a seller has several new-condition offers for the same product we keep its lowest positive price including shipping. That gives us a set of distinct sellers and their prices before we look at who won.

Among about 6.2 million product half-hours with at least two priced sellers, we can match the recorded winner to one of those sellers in about 5.2 million, across 739 products, and we set the others aside rather than assign the win to a rival.\footnote{Of 6,173,803 product half-hours with at least two priced sellers, 5,166,440 have a matched winner. Of the rest, 881,086 have an explicit outside outcome, 11,108 name a seller without a matching price, and 115,169 have an unknown or missing winner.} The comparison includes every seller with an observed quote, and Section~\ref{sec:histories-limits} discusses what this reconstruction can miss.

It is clear that this competition is not purely by price. In the matched half-hours the cheapest observed offer often does not win. In 2,171,541 of them (42.0\%) the winner charged more than the lowest observed price, and in 272,213 (5.3\%) it charged the highest observed price while at least one seller charged less. 

\subsection{Price and featured placement across all observed sellers}
In our empirical study, we want to estimate a multi-seller softmax allocation model, which is the natural extension from the two-seller softmax model. 
Let $S_{gt}$ be the observed set of sellers for product $g$ at half-hour $t$, and let $p_{igt}$ be seller $i$'s price including shipping. Conditional on the winner belonging to $S_{gt}$, we fit the multinomial logit
\begin{equation}
P_{igt}=
\frac{\exp(\alpha_{ig}-\lambda_{\rm all}\log p_{igt})}
     {\sum_{k\in S_{gt}}\exp(\alpha_{kg}-\lambda_{\rm all}\log p_{kgt})}.
\end{equation}
Here $P_{igt}$ is the fitted chance that seller $i$ wins the Buy Box, and with two sellers and equal intercepts the formula reduces to the softmax rule \eqref{primitive}. A seller may routinely beat its rivals on one product without being cheaper, and giving that seller its own intercept for that product lets us absorb a persistent advantage of this kind. The price slope is shared across sellers, so when $\lambda_{\rm all}>0$ means a higher own price lowers the seller's fitted odds against each rival, holding their prices fixed.

We maximize the log likelihood of the recorded winners, counting each half-hour once. Some sellers always lose to others in the observed comparisons. In order to solve that problem, we use the limiting likelihood, in which only comparisons within groups linked by wins in both directions, possibly through other sellers, contribute to the price slope. After excluding deterministic comparisons and products with no remaining price variation informative about the slope, 541 products and about 3.8 million half-hours contribute to the pooled estimate. We cluster standard errors by product rather than treat repeated observations of a product as independent.\footnote{We use a product-cluster sandwich covariance, the $G/(G-1)$ correction and $t_{G-1}$ critical values for $G$ informative products \citep{cluster}. This allows dependence within a product but does not account for shocks shared across products, including those affecting a seller active in several markets.}

\begin{table}[!ht]
\centering\small
\caption{Price sensitivity using all observed sellers}
\label{tab:all-sellers}
\begin{tabular}{lccc}
\toprule
& (1) & (2) & (3)\\
& Pooled & Amazon absent & Amazon present\\
\midrule
Price sensitivity $\lambda_{\rm all}$ & 6.04 & 3.53 & 7.44\\
& (0.70) & (1.28) & (0.76)\\
\addlinespace
Product--seller intercepts & Yes & Yes & Yes\\
Informative products & 541 & 165 & 429\\
Reconstructed half-hours & 3,775,857 & 810,458 & 2,953,371\\
\bottomrule
\end{tabular}
\par\smallskip
\begin{minipage}{.92\textwidth}\footnotesize
\emph{Notes:} Multinomial logit for the recorded winner; $\lambda_{\rm all}$ is the negative of the coefficient on log price including shipping. Standard errors clustered by product are in parentheses. Amazon is present if it has a quote in the original observed set, whether or not it wins. Each column fits its own product--seller intercepts and retains its own informative observations. 
\end{minipage}
\end{table}

Table~\ref{tab:all-sellers} reports the estimates. If one seller charges 1\% more and the others' prices are unchanged, its fitted odds of winning against any particular rival are multiplied by $1.01^{-6.04}$, a decline of about 5.8\%. This is a change in odds, not a 5.8 percentage-point drop in the chance of being featured, because the elasticity of that chance depends on the seller's initial share:
\begin{equation}
-\frac{\partial\log P_{igt}}{\partial\log p_{igt}}
=\lambda_{\rm all}(1-P_{igt}).
\end{equation}
For a seller with a fitted chance of one half, the local own-price elasticity is $-3.02$, which is $e=3.02$ in the notation of Section~\ref{sec:general-allocation}. One half is natural in the model, where two identical sellers split exposure at equal prices, whereas in the data two sellers can charge the same price and have different shares, and there may be more than two sellers. The same distinction matters when comparing our result with \citet{leemusolff}, whose estimate of about $-21$ averages the price elasticity of prominence across observations in a model that includes fulfillment and other attributes. There is a small difference that our $6.04$ is a price coefficient in log odds and $-3.02$ is an elasticity at one fitted share, so neither is directly comparable with theirs.

Table~\ref{tab:all-sellers} also shows that the fitted response is steeper when Amazon itself has a quote, although the products and competitive conditions differ across those columns as well, so Amazon's presence is only one of the differences between them.

The response also differs across product categories. Fitting the same all-seller specification separately for five groups of products gives $\hat\lambda=1.96$ in electronics (77 informative products; 95\% interval $[-0.54,4.46]$), $5.78$ in toys and hobbies (64 products; $[2.68,8.87]$), $6.28$ in health and personal care (97 products; $[2.52,10.03]$), $7.55$ in home products (109 products; $[5.33,9.78]$) and $8.20$ in the remaining categories (194 products; $[5.41,11.00]$).\footnote{Groups are built from the top-level Amazon category recorded in each product's Keepa data. Electronics includes cell phones and accessories; toys and hobbies combines toys and games, arts and crafts, and musical instruments; health and personal care combines health and household with beauty and personal care; and home combines home and kitchen, appliances, patio and garden, and tools and home improvement. The five groups together make up the pooled sample in Table~\ref{tab:all-sellers}.} Electronics is the only group whose interval includes zero, and that interval lies entirely below those for home products and for the remaining categories, which is consistent with little response to price in electronics. One possibility is that electronics sellers have better alternatives to Amazon, so the platform has more to lose by putting pressure on their margins.

\FloatBarrier
\subsection{Comparing only two sellers}
When a product has more than two offers, a pairwise comparison has to choose its pair. Under multinomial logit, the odds between two sellers chosen in advance do not depend on the other offers. Choosing the recorded winner and its cheapest rival is a different exercise, because the pair then depends on the outcome: the prices could be identical across two observations and we could still select a different pair simply because someone else won.

We compare the two fits on the same half-hours (about 2.5 million, across 476 products), keeping the winners, time weights and form of product--seller fixed effects the same. With all observed rivals the pooled sensitivity is $5.60$ (95\% interval $[4.16,7.04]$), and it drops to $0.79$ ($[-0.74,2.32]$) when we keep only the winner and cheapest rival on those half-hours, which shows how much the choice of rival matters in our data. When we instead use only products and times with exactly two priced sellers in the original roster, so that no pair has to be chosen, the estimate is $5.77$ ($[2.63,8.91]$).

Table~\ref{tab:pairs} returns to the samples of our first pairwise analysis, which selected the recorded winner and its cheapest rival. We track sellers by ID, and a spell continues if the same two sellers switch places in the Buy Box and ends when the selected pair changes or the half-hour series is interrupted. We keep spells on the same product in which both the winner and the relative price vary. In the first row of the table each spell has its own logit intercept, while the second and third rows use product--seller intercepts on those same half-hours, first with the pair alone and then with the other observed offers restored. Here the columns tell us whether Amazon is in the selected pair, whereas Table~\ref{tab:all-sellers} asks whether Amazon had an offer at all.
\begin{table}[!ht]
\centering\small
\caption{Price sensitivity on the winner--rival pair samples, holding winners and half-hours fixed}
\label{tab:pairs}
\begin{tabular}{lcc}
\toprule
& (1) & (2)\\
& Third-party pair & Amazon--third-party pair\\
\midrule
Selected pair, spell intercept & 4.50 & 8.87\\
& (1.56) & (2.14)\\
\addlinespace[3pt]
Selected pair, product--seller intercepts & 4.79 & 8.13\\
& (1.55) & (1.71)\\
\addlinespace[3pt]
All sellers, product--seller intercepts & 7.99 & 8.89\\
& (2.22) & (1.63)\\
\addlinespace
Informative products & 201 & 266\\
Spells & 664 & 822\\
Reconstructed half-hours & 335,200 & 765,003\\
\bottomrule
\end{tabular}
\par\smallskip
\begin{minipage}{.92\textwidth}\footnotesize
\emph{Notes:} Each entry is the fitted price sensitivity from a separate logit. Standard errors clustered by product are in parentheses. Each column uses the same half-hours in all three rows; product membership overlaps across columns (400 distinct products in total).
\end{minipage}
\end{table}

The two columns look quite different if we compare only the winners and their cheapest rivals, and restoring the other offers brings the point estimates closer on these particular half-hours.

Weighting matters as well, because the half-hour fit gives a product more weight when it has a longer informative history. If we keep only the noon observation each day, the point estimates are similar ($4.74$ and $9.28$), although the informative sample changes. Under equal total weight for every informative product, the estimates fall to $-0.31$ and $2.78$, with intervals $[-1.72,1.10]$ and $[-0.57,6.14]$ that both include zero, so we do not read the half-hour association as the response of a typical product.\footnote{A separate check keeps the winner--rival selection but requires both quotes to fall within their recorded availability-event endpoints. This leaves 138 and 186 products and gives sensitivities of $5.36$ ($[0.07,10.66]$) and $12.95$ ($[5.16,20.74]$). The restriction can remove genuinely stable prices as well as stale quotes, so it does not isolate the effect of measurement error.}

\FloatBarrier
\subsection{Nearly tied offers}
A small price cut may matter much more when two offers are nearly tied than when one is already substantially cheaper, and we investigate that possibility in the pair data. Let $p_{1gt}$ and $p_{2gt}$ be the two sellers' prices for product $g$ at time $t$, with the labels $1,2$ fixed by seller ID, and let $x_{gt}=\log(p_{1gt}/p_{2gt})$. In spell $s(g,t)$, the fitted chance that seller 1 wins is
\begin{gather*}
P_{1gt}=\Lambda\!\left(\alpha_{s(g,t)}-\lambda_N z_N(x_{gt})-\lambda_T z_T(x_{gt})\right),\\
z_N(x)=\max\{-h,\min(x,h)\},\qquad z_T(x)=x-z_N(x),
\end{gather*}
where $\Lambda(z)=(1+e^{-z})^{-1}$ and $h=\log(1.02)$, a band of 2\% that we set before fitting the model. Inside the band the slope of the fitted log odds is $-\lambda_N$, and outside it the slope is $-\lambda_T$, so that if the two coincide we are back to the spell logit with one slope. Using the same slope in both tails means the answer does not depend on which seller we label 1.

We compare the two slopes on the earlier reconstruction for which the spline was fitted, which covers the first 642 product histories over the same window and contains 143 third-party-pair products and 200 Amazon-pair products. The constant-slope estimates there were 3.35 and 7.34, and the two fits share the same observations, spells and weights, so they differ only in the shape of the price response.
\begin{table}[!ht]
\centering\small
\caption{Price sensitivity for nearly tied offers and for wider price gaps}
\label{tab:near-tie}
\begin{tabular}{lcc}
\toprule
& (1) & (2)\\
& Third-party pairs & Amazon--third-party pairs\\
\midrule
Near parity, $\widehat\lambda_N$ & 79.59 & 121.62\\
& (22.82) & (20.59)\\
\addlinespace[3pt]
Outside band, $\widehat\lambda_T$ & $-1.52$ & 0.86\\
& (1.56) & (2.04)\\
\addlinespace[3pt]
Near minus outside & 81.11 & 120.77\\
& (23.98) & (21.93)\\
\addlinespace
Informative products & 143 & 200\\
Reconstructed half-hours & 209,838 & 567,171\\
\bottomrule
\end{tabular}
\par\smallskip
\begin{minipage}{.92\textwidth}\footnotesize
\emph{Notes:} Logit with spell intercepts and separate price slopes inside and outside a 2\% band around equal prices. Standard errors clustered by product are in parentheses.
\end{minipage}
\end{table}

As Table~\ref{tab:near-tie} shows, a small price difference is strongly associated with who wins when the offers start close together, whereas once they are more than 2\% apart there is much less evidence that a wider gap matters. This matters for the model, whose seller starts from a tie when it decides whether to move a little away from the common recommendation. Its incentive depends on the elasticity at equal prices, which a single slope fitted over all gaps could miss and which the spline comes closer to measuring.

To check whether this is simply a difference between cheap and expensive products, we split the 297 distinct products into thirds by their median landed pair price, counting each product once when setting the cutoffs (\$12.945 and \$31.90). In each price group and for each pair type, the estimated near-parity slope is larger in magnitude than the outside slope, and all six difference intervals exclude zero before adjustment for multiple comparisons.\footnote{In the low-, middle- and high-price groups, the near-parity sensitivities are 84.7, 71.5 and 97.1 for third-party pairs and 94.7, 156.1 and 170.1 for Amazon pairs. The outside-band sensitivity for high-price Amazon pairs is $-7.02$ (95\% interval $[-13.99,-0.04]$). Group membership is the same for a product wherever it appears.}

\FloatBarrier
\subsection{Interpreting the estimates}\label{sec:histories-limits}
These estimates are associations, for two reasons. The first is measurement: a quote carried forward from an earlier observation may no longer be eligible for the Buy Box, so the observed sellers are not a verified list of the offers Amazon considered. Moreover, repeated half-hours also measure how long a recorded configuration persisted rather than how many shoppers saw each offer, and a switch in the recorded winner at unchanged prices could reflect a change in delivery terms rather than rotation between otherwise identical offers. The second reason, which would actually remain even with a perfectly synchronized roster, is that sellers choose their prices. A price cut and a faster delivery promise may arrive together, and a seller may cut its price because it anticipates losing the Buy Box, however a product--seller intercept absorbs only a persistent delivery advantage.

We also observed a small set of offers simultaneously, but these synchronized snapshots are too sparse for a slope estimate therefore we keep them separate from the reconstruction. The older ones comprise 114 usable snapshots with 15 relative-price changes and no winner switches, and by November 22 the newer ones comprised eight usable snapshots across five products, with two changes in relative price and one switch. Even in the longer histories too, if sellers tend to undercut by more than they need to win, we observe few offers near the switching price, which limits what we can learn about the response near a tie.

A convincing test would need to observe the offers eligible at the same instant, including their delivery terms, and isolate a price change unrelated to the other reasons one might be featured. Our data contain no such intervention, and better controls can help with observable differences but cannot by themselves create the missing price variation \citep{dml}. One might think a randomized change could take care of everything, however \citet{coop} explain why such changes must allow for effects on related products in their account of Amazon's own experiments.

Finally, one work we are currently doing right now is the demand prediction concerning the \emph{same product}: with cost and demand slope fixed, a seller should lose less exposure for a given percentage price increase on a high-demand day. One way to look for this pattern is to match each product to a Google Trends search term chosen in advance and interact daily search interest with log price in the all-seller model, where a positive interaction would mean a less negative price slope. We have not established this within-product result, and search interest is a proxy rather than an instrument by itself, since a promotion, for instance, could change searches and the mix of offers at the same time. A separate check is suggested by \citeauthor{kreps}'s (\citeyear{kreps}) study of information sharing among turkey processors, which asks whether the cost shocks implied by a model of conduct jump for the exchange's subscribers, relative to other producers, when the exchange ends. The analogue here would compare the costs needed to rationalize observed prices under a candidate allocation rule with independent cost records, which our offer histories do not contain.

\section{Conclusion}
 In our model, we have shown that the platform can design allocation to induce its wanted price. For sellers, raising the price risks more than lost sales from buyers who find it expensive. It can also cost the seller the chance to appear in front of those buyers at all. The platform can use that second margin to support a price below what either seller would choose under uniform exposure.

The theory says how much exposure a price increase has to cost: when both sellers have the same known cost $c$, the elasticity of exposure at equal prices has to be $c/(f-c)$. For relative-price rules with log exposure concave in the log price ratio, including logit and probit, that elasticity makes the recommended price the unique pure equilibrium. The shape of the allocation rule matters too, because with the same elasticity at equal prices, a seller that keeps most of its exposure after a large price increase can still gain from it.

In offer histories, featured placement moves with price, but the cheapest observed offer often does not win. A 1\% higher price goes with about 6\% lower odds of being featured against any given rival, and in 42\% of matched half-hours the featured seller charged more than the cheapest offer we observe. 

Consider who gains in the common-cost example. Moving from the uniform placement to the commission-maximizing rule takes the price down from 12 to 9. But it raises the price from Betrand competition's 6 to 9. We will need further assumptions on the utility function of the consumers and the alternative outcome to figure out the losses and gains. Also good to note that these comparisons keep quality, entry and search fixed. On Amazon, a buyer may prefer a more expensive offer that arrives tomorrow. \citet{leemusolff} find in their model fitted to Amazon sales that putting more weight on price can lower consumer surplus because buyers are steered away from offers they prefer. Our comparison isolates the price effect and leaves the value of those other offer characteristics aside. To learn which effect matters more in a given market, we would want to observe sales and delivery terms alongside the offers available at the moment of a change in placement.

The model also simplifies the sellers' side. Both sellers have the same known cost, whereas with different costs each seller would need its own elasticity, $c_i/(f-c_i)$, which a rule that treats the two sellers alike cannot provide. Our empirical analysis includes markets with more than two sellers; the equilibrium characterization here is for two. Sellers' responses over time could also change the answer. \citet{musolff} documents repricing strategies on Amazon in which one seller raises its price in anticipation that its rivals will follow, so a seller contemplating a cut today has to ask not only whether it will win the Buy Box, but also what price it will face tomorrow. There is a participation question too: would a seller keep listing if it believed that equally attractive offers did not get a fair chance at the Buy Box? The present model takes participation as given; and there is indeed a choice to add exit option to our model. Therefore there is a dynamic game angle that really interests us in the long term, which is something we will look into in the future.

\end{document}